\documentclass[10pt,twocolumn,twoside]{IEEEtran}

\IEEEoverridecommandlockouts                              

\usepackage{amsthm}
\usepackage{mathrsfs}
\usepackage{graphicx}
\usepackage{wrapfig,lipsum}
\usepackage{pgfplots}
\usepackage{amsmath,amssymb,amsfonts}  
\usepackage{mathtools}
\usepackage{tikz, tikzscale}
\usepackage{caption}
\usepackage{subcaption}
\usepackage{enumerate}
\usepackage{comment}
\usepackage{booktabs}
\usepackage{tikz}
\usepackage{url}
\usepackage{algorithm}
\usepackage{algpseudocode}
\usetikzlibrary{positioning,arrows.meta}
\newtheorem{lem}{Lemma}
\newtheorem{proposition}{Proposition}
\newtheorem{defin}{Definition}

\newtheorem{thm}{Theorem}
\newtheorem{remark}{Remark}
\newenvironment{lemma}{\begin{lem}}{\hfill  \end{lem}}
\newenvironment{definition}{\vskip 3pt\begin{defin}}{\vskip 3pt
\end{defin}}
\newenvironment{theorem}[1][\,\!]{\ignorespaces\begin{thm}[#1]\rm }{\hfill \mbox{\footnotesize$\square$} \end{thm}}

\title{\LARGE \bf
From Local to Global Identifiability of Dynamic Networks: Computing and Reducing the Identifiability Degree
}

\author{Nana Wang \quad  Julien M. Hendrickx \quad Dimos V. Dimarogonas
\thanks{*This work was supported in part by the Wallenberg AI, Autonomous Systems and Software Program (WASP) funded by the Knut and Alice Wallenberg (KAW) Foundation, and by the “SIDDARTA” ARC at UCLouvain. N. Wang and D. V. Dimarogonas are with the Division of Decision and Control Systems, KTH Royal Institute of Technology, SE-100 44 Stockholm, Sweden. email:
        {\tt\small \{nanaw, dimos\}@kth.se}. J. M. Hendrickx is with the ICTEAM
Institute, UCLouvain, B-1348, Louvain-la-Neuve, Belgium. email:
{\tt\small julien.hendrickx@uclouvain.be }%
}
}

\begin{document}

\maketitle
\thispagestyle{empty}
\pagestyle{empty}


\begin{abstract}
This paper studies the difference between local and global identifiability in dynamic networks. Global identifiability means that the observed input-output behavior uniquely determines the network parameters over the entire parameter space, whereas local identifiability requires uniqueness only in a neighborhood of the true parameters. When these properties hold for almost all parameter values, they are termed generic.
We show that generic local identifiability does not imply generic global identifiability: distinct parameter vectors may still generate the same input-output behavior.  We quantify this ambiguity by the generic identifiability degree, defined as the number of parameter vectors consistent with generic input-output behavior. We prove that this degree is finite under generic local identifiability and that degree one is equivalent to generic global identifiability. As a consequence, global identifiability is pseudo-generic: for a fixed network structure, it either holds for almost all parameter values or for almost none.
We further derive a computable upper bound on the degree and introduce numerical methods for computing it, providing the first practical test for generic global identifiability. Finally, when the degree exceeds one, we show how additional excitation, measurements, or prior knowledge of network modules can reduce the remaining ambiguity.
\end{abstract} 

\section{INTRODUCTION}

 Networked dynamical systems arise in many applications, including power systems, biological systems, sensor systems and social networks \cite{timme2014revealing, VandenHofSurvey2018}. These interconnections influence system-level properties such as stability and controllability
\cite{mesbahi2010graph}.  Recovering them requires exciting and
measuring a suitable set of nodes, and whether the modules
describing them can be recovered at all depends on where these
signals are placed, on the interconnection structure, and on which 
modules are known in advance.

We consider dynamic networks with known interconnection
structure, in which nodes carry signals and directed edges carry
transfer functions, called modules.  {Such networks model power
grids \cite{deka2017structure}, interactions between genes and enzymes in biochemical networks \cite{andrec2005inference},
and water distribution network \cite{rathore2023leakage}.} Some modules may be known,
and the remaining ones are to be identified from excitations
applied at some nodes and measurements taken at others. The
network is globally identifiable if sufficiently informative  {input-output} data
determine the unknown modules uniquely, and locally identifiable
if they do so among all modules in a neighborhood of the true
ones. Hence a network can be locally but not globally
identifiable,  {admitting several isolated sets of modules that produce the same input-output behavior.} Since identifiability may fail at special values of the unknown
modules, such as a vanishing module, both notions are considered
for all values except those on a lower-dimensional set, which
yields generic global and generic local identifiability.

By definition, generic global identifiability implies generic local identifiability, whereas the converse may not hold. {This question was raised in \cite{LegatHendrickxCDC}, and extensive searches over network structures initially found no counterexample \cite{LegatHendrickxCDC23,LegatThesis2025}. A counterexample was later reported  {very recently, and independently of
the present work,} in \cite{hansson2026generic}, where a six-node network with nine unknown modules admits exactly two parameter vectors consistent with generic data.  This establishes that a gap between these two notions exists.} 
Existing Jacobian-based rank conditions provide a computationally tractable characterization of generic local identifiability, whereas verifying generic global identifiability remains challenging beyond specific network classes \cite{LegatHendrickxCDC23,LegatThesis2025, HGBTAC2019, cheng2024identifiability}. 
This raises three fundamental questions: how can the ambiguity remaining under generic local identifiability be quantified, how can it be resolved, and can generic global identifiability be verified through a practical computational test?
To address these questions, we investigate the relationship between generic local and generic global identifiability through the generic identifiability degree. We further derive algebraic tools and introduce numerical methods for computing this degree and resolving the remaining parameter ambiguities.

The main contributions of this paper are summarized as follows.
\begin{enumerate}
    \item \textbf{Algebraic characterization:}
    We characterize the relationship between generic local and
    generic global identifiability through the generic
    identifiability degree. We establish that generic local
    identifiability implies a finite degree, whereas generic
    global identifiability holds precisely when the degree
    equals one. We further show that global identifiability is 
    pseudo-generic,  {not generic, as} it may hold or fail on a nonempty
    lower-dimensional set, and we illustrate both notions on
    a chain with generic identifiability degree one and on an acyclic network with
    degree two.

    \item \textbf{Degree computation:}
    We formulate the network identification problem as a
    polynomial system and develop a lifted bilinear
    representation that preserves the network structure.
    Based on this formulation, we derive algebraic upper
    bounds on the generic identifiability degree and
    investigate computational algebraic geometry methods
    for determining it. Together with the Jacobian rank
    criterion, this yields the first  {practical test} for
    verifying generic global identifiability.

    \item \textbf{Ambiguity resolution:}
    When the generic identifiability degree exceeds one,
    we characterize additional excitation and measurement
    signals that distinguish candidate networks and reduce
    the degree. We also investigate how prior knowledge
    of network modules can eliminate remaining parameter
    ambiguities, providing a systematic approach to
    achieving unique network identification.
\end{enumerate}

 The remainder of this paper is organized as follows. Section~\ref{sec:notions} introduces the network model and identifiability notions. Section~\ref{sec:degree} defines the generic identifiability degree $d$, classifies the problem into  generic non-local identifiability, generic local identifiability, and generic global identifiability, and illustrates these notions with examples. 
 Section~\ref{sec:computation} derives bounds on $d$ and presents methods for computing it. Section~\ref{sec:reduction} shows how to reduce $d$ through additional measurements, excitations, or prior information. Finally, Section~\ref{sec:con} concludes the paper.

Notation: Denote by $\mathbb{R}^{n}$, $\mathbb{C}^{n}$ and $\mathbb{Z}_{\ge 0}^{n}$  the
sets of real, complex and nonnegative integer $n$-dimensional vectors,
respectively.  Throughout, $\mathbb{C}^{m}$ denotes the affine $m$-space over $\mathbb{C}$. 
A set $V\subseteq \mathbb C^{m}$ is an \emph{affine variety} if it
is the common zero set of finitely many polynomials,  {that is, the
set of points satisfying finitely many polynomial equations
simultaneously \cite{CLO}, such as the line $\{\theta_{1}^\circ=0\}$ in Section~\ref{sec:example}.} It is
\emph{proper} if $V\neq \mathbb C^{m}$, in which case its
dimension is lower than $m$.
For a differentiable map $f:U\to \mathbb{C}^{p}$ with $U\subseteq \mathbb{C}^{m}$
open, $Df(u)=\big[\partial f_{\ell}/\partial u_{j}\big]\in
\mathbb{C}^{\,p\times m}$ is its Jacobian matrix at $u\in U$,  {and for
$u=(u^{\circ},u^{\bullet})$, $D_{u^{\circ}}f(u)$ is the submatrix
of the columns of $u^{\circ}$.}
The \emph{fiber} of $f$
through  {$u_{0}=(u_{0}^{\circ},u_{0}^{\bullet})\in U$
is the set
$\{u^{\circ}:(u^{\circ},u_{0}^{\bullet})\in U,\
f(u^{\circ},u_{0}^{\bullet})=f(u_{0})\}$ of first components
with the same image at the fixed second component.}
 A square matrix $G$ is nilpotent if some power of it is the zero matrix: $G^{j}=0$ for some integer $j\ge1$. For a finite set $S$, $|S|$ denotes its cardinality.

\section{Preliminary}
\label{sec:notions}

\subsection{Network model and identification map}

Consider a dynamic network with node signals $w(t)\in\mathbb{R}^{n}$,
external excitations $r(t)\in \mathbb{R}^{n_{\mathcal B}}$, and measurements $y(t)\in \mathbb{R}^{n_{\mathcal C}}$,  described by
\begin{equation}\label{eq:network}
 w(t)= G(q)\,w(t) + B\,r(t),\qquad y(t) = C\,w(t),
\end{equation}
where $q$ denotes the forward-shift operator with $q^{-1}w_{i}(t)=w_{i}(t-1)$ and
$G(q)$ is the transfer matrix with $G_{ii}=0$ whose entry
$G_{ij}(q)$, the \emph{module} of the directed edge $(i,j)$ from node $j$ to node $i$,  
describes how node signal $w_i$ influences node signal $w_j$;
$B\in\{0,1\}^{n\times n_{\mathcal B}}$ selects the excited nodes
$\mathcal{B}$ and $C\in\{0,1\}^{n_{\mathcal C}\times n}$ selects the
measured nodes $\mathcal{C}$. 
The interconnection structure (the zero pattern of $G(q)$) is known,  {and the edge set $E$ splits into known edges
$E^{\bullet}$ and unknown edges $E^{\circ}$. Accordingly, } 
$G(q )=G^{\bullet}(q,\theta^{\bullet})+G^{\circ}(q,\theta^{\circ})$,
 {where the \emph{known} modules $G^{\bullet}(q,\theta^{\bullet})$
are proper rational transfer functions specified by an a priori
known parameter vector $\theta^{\bullet}\in \mathbb{C}^{m^{\bullet}}$, and
the \emph{unknown} modules $G^{\circ}(q,\theta^{\circ})$ are
parametrized by the unknown parameter vector
$\theta^{\circ}\in \mathbb{C}^{m^{\circ}}$. Since each edge carries one module, $m^{\bullet}=|E^{\bullet}|$
and $m^{\circ}=|E^{\circ}|$.} Following \cite{LegatThesis2025}, we carry out the analysis in the
scalar evaluation of this model set, in which each module is
replaced by a scalar parameter $\theta_e\in \mathbb{C}$, one per edge.  {Note that the modules of existing edges are nonzero. }
 The parameters are collected in  {
$\theta=(\theta^{\circ},\theta^{\bullet})\in \mathbb{C}^{m}$ with
$m=m^{\circ}+m^{\bullet}$.}

Generic identifiability properties of the
transfer-function model set coincide with those of the scalar
evaluation \cite[Thm.~ 4.11]{LegatThesis2025}. We denote the
resulting matrix by $G(\theta)=G^{\bullet}(\theta^{\bullet})+G^{\circ}(\theta)$.

 {The model is written in discrete time, but the results concern
the transfer matrix $C(I-G)^{-1}B$ as a matrix of rational
functions in one variable and apply equally in continuous time,
with $q$ replaced by the differential operator.}

What the external data can reveal about \eqref{eq:network} is the
transfer matrix from  $r(t)$ to $y(t)$.
Define
$$ \Theta=\{\theta\in \mathbb{C}^{m}:\det(I-G(\theta))\neq0\}$$ 
and 
 $\Theta^{\circ}=\{\theta^{\circ}\in \mathbb{C}^{m^{\circ}}:
(\theta^{\circ},\theta^{\bullet})\in\Theta\}$
the sets of the well-posed parameters and their unknown parts at the given
known modules $\theta^{\bullet}$.
Define the \emph{identification map}
\begin{equation}\label{eq:hdef}
 h:\Theta\rightarrow \mathbb{C}^{p},\quad
 h(\theta)=\operatorname{vec}\,C\,(I-G(\theta))^{-1}B,
\end{equation}
where $p=n_{\mathcal B}\,n_{\mathcal C}$.

\subsection{Global, generic global, and generic local identifiability}
\begin{definition}[Definition~2.3 in \cite{LegatThesis2025}] \label{def1}
 A property  is  \emph{generic} if  for it either holds: 1) for
\emph{almost all variables}, i.e. for all
$\theta\in\Theta$ except possibly those lying on a subset of
dimension lower than $m$; 2) for no $\theta\in \Theta$.
\end{definition}

\begin{definition}[Definition~2.4 in \cite{LegatThesis2025}]\label{def2}
 A property  is \emph{pseudo-generic} if  it either holds:  1) for
\emph{almost all variables}, i.e. for all
$\theta\in\Theta$ except possibly those lying on a subset of
dimension lower than $m$; 2) for almost no variables, i.e. only for $\theta$ lying on a subset of
dimension lower than $m$.
\end{definition}

Since the
complement of $\Theta$ in $\mathbb C^{m}$ is the zero set of
$\det(I-G(\theta))$ and has dimension lower than $m$, genericity over
$\Theta$ and over $\mathbb C^{m}$ coincide.

\begin{definition}[ {(generic)} global identifiability {\cite[Def.~2.2]{LegatThesis2025}}]
\label{def:global}
The network \eqref{eq:network} is \emph{globally identifiable at}
$\theta = (\theta^\circ, \theta^{\bullet}) \in\Theta$ if for all $\tilde\theta^\circ \in\Theta^\circ$,
\[
h(\tilde \theta^\circ,  \theta^{\bullet} )=h(\theta)\ \Longrightarrow\ \tilde\theta {^\circ=\theta^\circ}.
\]
An individual unknown edge $e$ is globally identifiable at $\theta$ if
$h(\tilde \theta^\circ,  \theta^{\bullet})=h(\theta)$ implies $ {\tilde\theta_e^\circ=\theta_e^\circ}$. The network \eqref{eq:network} is \emph{generically globally identifiable}  if
 it is globally
identifiable  at almost every
$\theta\in\Theta$.
\end{definition}

\begin{definition}[(generic) local identifiability {\cite[Def.~4.1]{LegatThesis2025}} ]
\label{def:genlocal}
The network \eqref{eq:network} is \emph{locally identifiable} at $\theta = (\theta^\circ, \theta^{\bullet}) \in\Theta$ if  $\theta^{\circ}$
has a neighbourhood
$\mathcal N(\theta^\circ)\subseteq \mathbb{C}^{m^{\circ}}$  such that for all
$\tilde\theta^\circ  \in\mathcal{N}(\theta^\circ)\cap\Theta^\circ$,
\[
h(\tilde \theta^\circ,  \theta^{\bullet})=h(\theta)\ \Longrightarrow\ \tilde\theta {^\circ=\theta^\circ} .
\]
 {The network \eqref{eq:network} is generically locally identifiable if it is locally identifiable at almost every
$\theta\in\Theta$.}
\end{definition}
 {Intuitively, global identifiability excludes any distinct parameter producing the same input-output behavior, while local identifiability excludes only nearby alternatives.}
 {Identifiability concerns the unknown part $\theta^{\circ}$ at the
given value of $\theta^{\bullet}$, while genericity is understood
in the full parameter $\theta=(\theta^{\circ},\theta^{\bullet})$,
for all $\theta\in\Theta$ except those on a subset of dimension
lower than $m$.}

Trivially,
(generic) global identifiability implies (generic) local identifiability. The central question of this paper is how to quantify the gap between these two notions. 

\section{The generic identifiability degree}
\label{sec:degree}
This section characterizes generic local identifiability and introduces the generic identifiability degree, which represents the number of distinct parameter vectors consistent with the same input-output data and distinguishes generic local from generic global identifiability. Illustrative examples are provided to demonstrate these notions.

\subsection{Definition and trichotomy}
Generic local identifiability admits an algebraic test: it holds if and
only if the Jacobian matrix has full generic column rank
\cite[Cor.~4.1]{LegatHendrickxCDC},
\begin{equation}\label{eq:ranktest}
 \operatorname{rank}  {D_{\theta^{\circ}}h(\theta)=m^{\circ}} \quad\text{for generic }\theta.
\end{equation}
Here, generic $\theta$ means all $\theta\in\Theta$ except
those on a subset of dimension lower than $m$.  {The rank of $D_{\theta^{\circ}}h(\theta)$ drops exactly where
finitely many polynomial expressions in $\theta$ vanish together,
on a proper affine variety or all of $\Theta$. Hence,} 
\eqref{eq:ranktest} holds for almost all $\theta$ or for almost none, and
one rank evaluation at a random point decides it with probability
one.

For $\theta \in\Theta$, let
 {\[
\mathcal{X}_{\theta}=\{\tilde\theta^{\circ}\in\Theta^{\circ}:\
h(\tilde\theta^{\circ},\theta^{\bullet})=h(\theta)\}
\]
be the fiber of $h$ through $\theta$ at the given known modules, the set of unknown
parameters indistinguishable from $\theta^{\circ}$ at the given
known modules.}
A fiber
$\mathcal{X}_{\theta}$ at a generic $\theta$ is called a
\emph{generic fiber}.

\begin{proposition}\label{prop:degree}
Assume \eqref{eq:ranktest} holds. Then there is a finite integer $d\ge1$
such that $|\mathcal{X}_{\theta}|=d$ for almost all $\theta\in\Theta$.
\end{proposition}

\begin{proof}
By the Jacobian criterion for algebraic independence
\cite[Thm.~8]{BeeckenMittmannSaxena2013},
\eqref{eq:ranktest} holds if and only if  the maximum number
of algebraically independent functions among
$h_1,\ldots,h_p$ equals $m^{\circ}$.
 {Thus, the rational functions of
$\theta^{\circ}$ form a finite-dimensional vector space over the
rational functions of the observations.}
By \cite[Prop.~7.16]{Harris}, the generic fiber
therefore contains a constant finite number
$d\ge1$ of distinct points.
\end{proof}

We call $d$  the
\emph{generic identifiability degree} of the network, which is the  cardinality of $\mathcal{X}_{\theta} $ generically. 
Proposition~\ref{prop:degree} shows that generic local identifiability implies that $d$ is finite. 
Thus $d$ is the number of parameter values compatible with a generic observation.

\begin{thm}[trichotomy]\label{prop:trichotomy}
For the map \eqref{eq:hdef}, exactly one of the following holds.
\begin{enumerate}
\item[\textup{(i)}] If $\operatorname{rank} {D_{\theta^{\circ}}h(\theta)<m^{\circ}}$ generically, then the
generic fiber has positive dimension, and the network \eqref{eq:network} is not generically
locally identifiable.
\item[\textup{(ii)}] If  { $\operatorname{rank} D_{\theta^{\circ}}h(\theta)=m^{\circ}$  generically} and $d\ge2$, then the
generic fiber consists of $d$ isolated points, and the network \eqref{eq:network} is
generically locally identifiable but not generically globally
identifiable.
\item[\textup{(iii)}] If  { $\operatorname{rank} D_{\theta^{\circ}}h(\theta)=m^{\circ}$  generically} holds and $d=1$, then the network \eqref{eq:network} is
generically globally identifiable.
\end{enumerate}
\end{thm}

\begin{proof}
If the generic rank of $ {D_{\theta^{\circ}}h(\theta)}$ is $r<m^{\circ}$, the fiber dimension theorem
\cite[\S I.6.3]{Shafarevich} gives
$\dim \mathcal{X}_{\theta}=m^{\circ}-r>0$ for generic $\theta$, so every
neighbourhood of $\theta^{\circ}$ meets $\mathcal X_\theta \setminus\{\theta^{\circ}\}$:
case (i).  If  { $\operatorname{rank} D_{\theta^{\circ}}h(\theta)=m^{\circ}$  generically}, Proposition~\ref{prop:degree} gives an
integer $d\ge1$ with $|\mathcal{X}_{\theta}|=d$ for generic
$\theta$. The $d$ points of $\mathcal{X}_{\theta}$ are pairwise
separated by Euclidean balls, so $\theta^{\circ}$ admits a neighbourhood
$\mathcal N(\theta^{\circ})$ with
$\mathcal N(\theta^{\circ})\cap\mathcal{X}_{\theta}=\{\theta^{\circ}\}$. Thus the
network \eqref{eq:network} is generically locally identifiable. If $d\ge2$, a generic
$\theta$ shares its observation with the $d-1\ge1$ remaining points
of $\mathcal{X}_{\theta}$, so generic global identifiability fails,
giving case (ii).
Finally, suppose   { $\operatorname{rank} D_{\theta^{\circ}}h(\theta)=m^{\circ}$  generically} and $d=1$. Then
$|\mathcal{X}_{\theta}|=1$ for generic $\theta$, i.e.\
$h(\tilde\theta^{\circ},\theta^{\bullet})=h(\theta)$ implies $\tilde\theta^{\circ}=\theta^{\circ}$, so the
network \eqref{eq:network} is generically globally identifiable,  giving
case (iii).
\end{proof}

\begin{remark}
{The generic identifiability degree $d$ does not necessarily
coincide with the maximum fiber cardinality
$\max_{\theta^\circ\in\Theta}d(\theta^\circ)$. A ten-node acyclic network with all $23$ modules unknown has
$d=1$, while $|\mathcal X_{\theta}|=2$ at a specific real
parameter at which $D_{\theta^{\circ}}h$ has full column rank. Its construction is provided at
\url{https://nana-w.github.io/Network-identifiability/}.
Therefore,  a point $\theta$ with $|\mathcal X_{\theta}|\ge2$ and
$D_{\theta^{\circ}}h$ of full column rank does not imply that the
network is not generically globally identifiable.
 Only the count at a random parameter does.
 }
\end{remark}

\begin{remark}\label{rem:edge}
Under \eqref{eq:ranktest}, an unknown module $e$ is
generically globally identifiable if and only if its
parameter $\theta_e$ takes the same value at every point
of the generic fiber. 
While the generic identifiability degree $d$ characterizes
the ambiguity of the entire network, module-level
identifiability reveals which unknown edges remain
ambiguous. 
\end{remark}

Local identifiability at $\theta$ is a  {pseudo-generic property in the sense of Definition~\ref{def2} by \cite{LegatThesis2025} } and now we show that global identifiability is pseudo-generic as well. 

\begin{theorem}[pseudo-genericity of global identifiability]
\label{lem:pseudogeneric}
The property that the network \eqref{eq:network} is globally
identifiable at $\theta\in\Theta$ is pseudo-generic, in the sense
of Definition~\ref{def2}, for the class of identification maps $h$.
\end{theorem}

\begin{proof}
Let $\mathcal G=\{\theta\in\Theta :h^{-1}(h(\theta))=\theta^{\circ}\}$
and consider the three cases of Theorem~\ref{prop:trichotomy}. In
case (iii) the fiber of every generic $\theta$ is $\mathcal{X}_{\theta}=\{\theta^{\circ}\}$,
so $\mathcal G$ contains all of $\Theta$ except a subset of
dimension lower than $m$, and the property holds for almost all
parameters. In case (ii) the fiber of every generic $\theta$
contains a point distinct from $\theta^{\circ}$, and in case (i) the
fiber of every generic $\theta$ is positive-dimensional. In cases (i) and (ii), no generic $\theta$ lies in $\mathcal G$, so $\mathcal G$
is contained in a subset of $\Theta$ of dimension lower than
$m$, and the property holds for almost no parameters.
\end{proof}

\subsection{Examples}
\label{sec:example}
Two acyclic networks illustrate the notions of this section. The
first has generic identifiability degree one and the second has
degree two, and together they show that global identifiability is pseudo-generic but not generic.

\subsubsection{A chain with $d=1$}
Consider the chain network $1\to2\to3$ with unknown gains $\theta^\circ_{1}$ on
the edge  { $(2,1)$}
and $\theta^\circ_{2}$ on the edge  {$(3,2)$},
node~$1$
excited and nodes $2$ and $3$ measured. The network is acyclic, so
$\Theta=\mathbb{C}^{2}$, and
\[
h(\theta^\circ)=\begin{pmatrix}\theta_{1}\\ \theta^\circ_{1}\theta^\circ_{2}\end{pmatrix},
\qquad
Dh(\theta^\circ)=\begin{pmatrix}1&0\\ \theta^\circ_{2}&\theta^\circ_{1}\end{pmatrix},
\]
with $\det Dh=\theta^\circ_{1}$. Condition \eqref{eq:ranktest} holds
outside the line $\{\theta_{1}^\circ=0\}$. For $\tilde\theta^\circ$ with
$h(\tilde\theta^\circ)=h(\theta^\circ)$ the first entry gives
$\tilde\theta_{1}=\theta^\circ_{1}$ and the second gives
$\theta^\circ_{1}(\tilde\theta^\circ_{2}-\theta^\circ_{2})=0$, so the fiber is
$\{\theta^\circ\}$ whenever $\theta^\circ_{1}\neq0$ and the line
$\{(0,t):t\in \mathbb{C}\}$ when $\theta^\circ_{1}=0$. Hence $d=1$ and the
network is generically globally identifiable, and it is globally
identifiable at every $\theta^\circ$ with $\theta^\circ_{1}\neq0$ and at no
$\theta^\circ$ with $\theta^\circ_{1}=0$.

\subsubsection{A network with $d=2$}

\begin{figure}[t]
\centering
\begin{tikzpicture}[
  node distance=14mm and 17mm,
  every node/.style={font=\small},
  sig/.style={circle,draw,fill=black!8,minimum size=7mm,inner sep=1pt},
  exc/.style={sig,fill=green!12},
  mea/.style={sig,fill=red!12},
  known/.style={-{Stealth[length=2.4mm]},thick},
  unknown/.style={-{Stealth[length=2.4mm]},thick,blue},
  direct/.style={-{Stealth[length=2.4mm]},thick,orange},
  lab/.style={font=\small,fill=white,inner sep=1pt}]

 \node[exc] (e1) {$e_1$};
 \node[exc] (e2) [above=10mm of e1] {$e_2$};
 \node[sig] (a)  [right=of e2] {$a$};
 \node[sig] (b)  [right=of e1] {$b$};
 \node[sig] (c)  [right=of a] {$c$};
 \node[sig] (d)  [right=of b] {$d$};
 \node[mea] (m1) [right=of c] {$m_1$};
 \node[mea] (m2) [right=of d] {$m_2$};

 \draw[known] (e1) -- node[lab,pos=0.35]{$g_1$} (a);
 \draw[known] (e1) -- node[lab,below]{$g_2$} (b);
 \draw[known] (e2) -- node[lab,above]{$g_3$} (a);
 \draw[unknown] (a) -- node[lab,above]{$x$} (c);
 \draw[known] (c) -- node[lab,pos=0.35]{$g_4$} (b);
 \draw[unknown] (b) -- node[lab,below]{$y$} (d);
 \draw[known] (c) -- node[lab,above]{$g_5$} (m1);
 \draw[known] (d) -- node[lab,pos=0.3]{$g_6$} (m1);
 \draw[known] (c) to[bend left=12] node[lab,pos=0.62]{$g_8$} (m2);
 \draw[known] (d) -- node[lab,below]{$g_7$} (m2);
 \draw[direct] (e2) to[bend left=26] node[lab,above]{$w$} (m1);
 \draw[direct] (e1) to[bend right=26] node[lab,below]{$z$} (m2);
\end{tikzpicture}
\caption{Example network with generic identifiability degree $d=2$. Excited
nodes $\mathcal{B}=\{e_1,e_2\}$ (green), measured nodes
$\mathcal{C}=\{m_1,m_2\}$ (red); unknown modules $x,y$ (blue) and
$w,z$ (orange); all remaining edges are known, with the indicated
gains. The known edge $ (b,c)$  couples the two unknown modules $x$
and $y$ and generates the product terms $xy$ in \eqref{eq:hex}.}
\label{fig:example}
\end{figure}
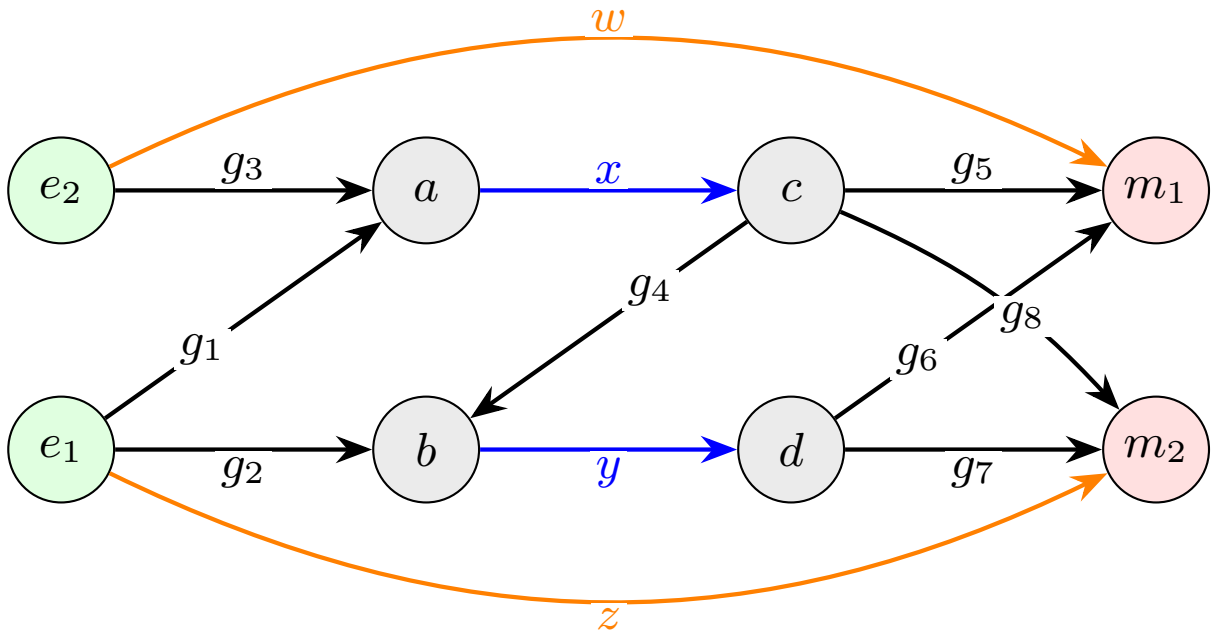

Consider the $8$-node acyclic network of Fig.~\ref{fig:example},
with excited nodes $\mathcal{B}=\{e_1,e_2\}$, measured nodes
$\mathcal{C}=\{m_1,m_2\}$, four unknown modules $x=G_{ca}$,
$y=G_{db}$, $w=G_{m_1e_2}$ and $z=G_{m_2e_1}$ collected in
$\theta^{\circ}=(x,y,w,z)$, and known modules
$\theta^{\bullet}=(g_1,\dots,g_8)$ on the edges $(a,e_1)$,
$(b,e_1)$, $(a,e_2)$, $(b,c)$, $(m_1,c)$, $(m_1,d)$, $(m_2,d)$ and
$(m_2,c)$. Since the graph is acyclic, $G(\theta)$ is nilpotent,
$\Theta=\mathbb{C}^{12}$, and every entry $T_{ij}$ of
$(I-G(\theta))^{-1}$, the transfer from node $j$ to node $i$, is
the sum over the directed paths from $j$ to $i$ of the products of
the gains along the path, so $m^{\circ}=p=4$.

\emph{Fixed known gains.} We first fix
$\theta^{\bullet}=(1,\dots,1,2)$. Enumerating the paths gives
\begin{equation}\label{eq:hnum}
 h=\begin{pmatrix}T_{m_1e_1}\\ T_{m_2e_2}\\ T_{m_1e_2}\\ T_{m_2e_1}\end{pmatrix}
 =\begin{pmatrix}x+y+xy\\ 2x+xy\\ x+xy+w\\ 2x+y+xy+z\end{pmatrix},
\end{equation}
where for instance $T_{m_1e_1}$ collects the paths $e_1\,a\,c\,m_1$,
$e_1\,b\,d\,m_1$ and $e_1\,a\,c\,b\,d\,m_1$ with gains $x$, $y$
and $xy$. The Jacobian matrix is
\begin{equation}\label{eq:Jnum}
 D_{\theta^{\circ}}h(\theta)=
 \begin{bmatrix}
  1+y & 1+x & 0 & 0\\
  2+y & x   & 0 & 0\\
  1+y & x   & 1 & 0\\
  2+y & 1+x & 0 & 1
 \end{bmatrix},
\end{equation}
with $\det D_{\theta^{\circ}}h(\theta)=-(x+y+2)$ by block
triangularity, so \eqref{eq:ranktest} holds outside
\begin{equation}\label{eq:branchnum}
 V'=\{\theta^{\circ}\in\mathbb{C}^{4}:\ x+y+2=0\}
\end{equation}
and the network is generically locally identifiable. Write the
observation as $(A,P,Q,D)=h(\theta)$ and $\delta=P-A=x-y$.
Substituting $y=x-\delta$ into $P=2x+xy$ gives
\begin{equation}\label{eq:quad}
 x^{2}+(2-\delta)\,x-P=0,
\end{equation}
whose discriminant, with $A$ and $P$ generated by $\theta$, is
$(x+y+2)^{2}$, and $y=x-\delta$, $w=Q-x-xy$, $z=D-2x-y-xy$ follow
from each root. For $\theta^{\circ}\notin V'$ the roots are
distinct, so $|\mathcal{X}_{\theta}|=2$ and $d=2$, and the
network is generically locally but not generically globally
identifiable. For $\theta^{\circ}\in V'$ the roots coincide, the
fiber is $\{\theta^{\circ}\}$, and the network is globally
identifiable at such points although not generically.

\emph{Generic known gains.} With $\theta^{\bullet}$ left free,
the same enumeration gives
\begin{equation}\label{eq:hex}
 h(\theta)=
 \begin{pmatrix}
g_1g_5\,x+g_2g_6\,y+g_1g_4g_6\,xy\\
  g_3g_8\,x+g_3g_4g_7\,xy\\
  g_3g_5\,x+g_3g_4g_6\,xy+w\\
g_1g_8\,x+g_2g_7\,y+g_1g_4g_7\,xy+z
 \end{pmatrix},
\end{equation}
with $\det D_{\theta^{\circ}}h(\theta)=g_3L(\theta)$ for
$L=g_1g_4(g_5g_7-g_6g_8)\,x-g_2g_4g_6g_7\,y-g_2g_6g_8$, so
\eqref{eq:ranktest} holds outside the hyperplane
$V=\{\theta\in\Theta:L(\theta)=0\}$ of dimension eleven.
Eliminating $y$ between the first two entries gives
\begin{equation}\label{eq:quadg}
 g_1g_3g_4(g_5g_7-g_6g_8)\,x^{2}+\Omega\,x+g_2g_6P=0,
\end{equation}
with $\Omega=g_1g_4g_6P-g_3g_4g_7A-g_2g_3g_6g_8$, a quadratic with
two distinct roots exactly when $g_5g_7\neq g_6g_8$ and
$L(\theta)\neq0$, since the gains of existing edges are nonzero.
Both conditions hold for generic $\theta$, so $d=2$ in the known
and unknown modules alike, with $V'$ the slice of $V$ at the fixed
gains. On the exceptional set, where $g_5g_7=g_6g_8$ or
$L(\theta)=0$, \eqref{eq:quadg} has a single root and the network
is globally identifiable at such $\theta$ although not generically.

\subsubsection{Pseudo-genericity}
The two examples realize the two alternatives of
Definition~\ref{def2} for the property that the network is
globally identifiable at $\theta$, and in both the exceptional
set is nonempty. In the chain network, the property holds for almost all
parameters and fails on the line $\{\theta_{1}=0\}$. In the
$8$-node network it holds for almost no parameters and holds on the exceptional set where $g_5g_7=g_6g_8$ or
$L(\theta)=0$. Neither alternative of
Definition~\ref{def1} occurs, so the property is pseudo-generic,
in accordance with Theorem~\ref{lem:pseudogeneric}, and not
generic.

\section{Computing the generic identifiability degree}
\label{sec:computation}

This section presents computational methods for determining
the generic identifiability degree $d$. We first formulate
two equivalent polynomial systems whose solutions characterize
the generic fiber: an eliminated form involving only the unknown
parameters and a lifted bilinear form that preserves the network
structure. We then derive algebraic bounds on $d$ using the
Newton polytopes of the lifted system and discuss methods for
computing the fiber and determining its cardinality.

\subsection{Two forms of the fiber system}
\label{sec:forms}
In the scalar evaluation, an experiment applies an excitation
$r\in \mathbb{R}^{n_{\mathcal B}}$ and records the measurements
$y=C(I-G(\theta))^{-1}Br$. Collecting $n_{\mathcal B}$ experiments
as the columns of $R\in \mathbb{R}^{n_{\mathcal B}\times n_{\mathcal B}}$,
the data are
\[
 Y=C(I-G(\theta))^{-1}B\,R .
\]
If the experiments are independent, $R$ is invertible, so the data
determine $C(I-G(\theta))^{-1}B=YR^{-1}$. We
therefore take $R=I$ without loss of generality, so that the data
coincide with $h(\theta)$ in matrix form. For a true parameter 
 {$\theta^{\star}=(\theta^{\circ\star},\theta^{\bullet})$, with
$\theta^{\bullet}$ the known modules,}
we write $Y^{\star}=C(I-G(\theta^{\star}))^{-1}B$. 
The degree is computed by drawing a random rational
$\theta^{\star}\in\Theta$,
solving the polynomial system $h(\theta^{\circ},\theta^{\bullet\star})=h(\theta^{\star})$,
whose solution set is the fiber $\mathcal{X}_{\theta^{\star}}$,
and counting the solutions in $\Theta^{\circ}$.
We first present two equivalent
forms of this system.

\subsubsection{Eliminated form}
The first form works directly with the identification map
\eqref{eq:hdef}:
\begin{equation}\label{eq:fibsysA}
  {h(\theta^{\circ},\theta^{\bullet\star})}=h(\theta^{\star}),
\end{equation}
a system in the  {$m^{\circ}$ unknown}  parameters alone.  For an acyclic network, each entry of $C(I-G(\theta))^{-1}B$ is a
polynomial in $\theta$, namely the sum, over all directed paths from
the exciting node to the measured node, of the products of the edge
gains along the path (the acyclic case of Mason's gain formula
\cite{Mason1956}). Since a path traverses each edge at most once,
every parameter appears with degree at most one in each monomial,
and \eqref{eq:fibsysA} is a polynomial system that is affine in each
$\theta_{e}$ separately.
For a cyclic network, the entries of $(I-G(\theta))^{-1}$ are
rational with common denominator $\det(I-G(\theta))$; clearing
denominators yields again a polynomial system, and solutions with
$\det(I-G(\theta))=0$,  {where
$(I-G(\theta))^{-1}$ is undefined,} are discarded. The eliminated form uses only the unknown parameters, and for small acyclic networks it can
be solved in closed form. Its
cost is the symbolic inverse: in the cyclic case the cleared
numerators are dense polynomials of high degree, and path enumeration itself can be exponential in the network size.

To avoid the computational cost of symbolic inversion,
we introduce a sparse lifted formulation.

\subsubsection{Lifted bilinear form}
\label{sec:lifted}
The second form avoids the inversion by retaining the node responses
as auxiliary variables. Introducing the latent response
matrix $X=(I-G(\theta))^{-1}B\in \mathbb{C}^{n\times n_{\mathcal B}}$,
the fiber \eqref{eq:fibsysA}  is equivalent to  the
polynomial system
\begin{equation}\label{eq:bilinear}
 \big(I-G( {\theta^{\circ},\theta^{\bullet\star}})\big)X=B,\qquad C X=Y^{\star} ,
\end{equation}
in the variables $(\theta^{\circ},X)$. Let $\mathcal N_i^\bullet
=\{j:(i,j)\in\mathcal E^\bullet\}$
denote the set of in-neighbors of node $i$
connected through known edges. Row $(i,r)$ of the first block can be written as
\begin{equation}\label{eq:rowform}
 X_{ir}-\sum_{j\in N_i^{\bullet}}g_{ij}X_{jr}
        -\sum_{e=(i,j)\in\mathcal{E}^\circ}\theta_e X_{jr}=B_{ir},
\end{equation}
so every equation is affine in  {$\theta^{\circ}$} for fixed $X$, and affine in $X$ for fixed $\theta^{\circ}$,
with monomials dictated by the in-edges of node $i$. Substituting the
 rows $CX=Y^\star$ leaves
$n_X:=(n-n_{\mathcal C})\,n_{\mathcal B}$ latent variables and
$N:=n\,n_{\mathcal B}$ equations. The system is square if
and only if
$m^{\circ}=p$, which we assume for the bounds below.
\begin{lemma}[Lifting does not change the degree]\label{lem:lift}
The map $(\theta {^{\circ}},X)\mapsto\theta {^{\circ}}$ is a bijection between the
solutions of \eqref{eq:bilinear} with $\theta {^{\circ}}\in\Theta {^{\circ}}$ and the
fiber $\mathcal X_{\theta^{\star}}$. Hence the number of such$\mathcal X_{\theta^{\star}}$ 
solutions equals $d$   {for generic $\theta^{\star}$}.
\end{lemma}

\begin{proof}
For $\theta {^{\circ}}\in\Theta {^{\circ}}$, the first block of \eqref{eq:bilinear} has
the unique solution $X=(I-G(\theta))^{-1}B$, and the second block
becomes $h(\theta^{\circ},\theta^{\bullet\star})=h(\theta^\star)$. Hence
$(\theta {^{\circ}},X)\mapsto\theta {^{\circ}}$ maps solutions of \eqref{eq:bilinear} with
$\theta {^{\circ}}\in\Theta {^{\circ}}$ injectively into $\mathcal X_{\theta^{\star}}$,
and $\theta {^{\circ}} \mapsto(\theta {^{\circ}},(I-G(\theta {^{\circ}, \theta^{\bullet\star} }))^{-1}B)$ is its inverse, so
the map is a bijection. For generic $\theta^\star$ the fiber has
$d$ points, so the number of solutions
of \eqref{eq:bilinear} with $\theta {^{\circ}}\in\Theta {^{\circ}}$ equals $d$. 
\end{proof}

By Lemma~\ref{lem:lift}, the number of solutions of
\eqref{eq:bilinear} with  {$\theta^{\circ}\in\Theta^{\circ}$}  equals  $d$.
For cyclic networks,  {solutions outside
$\Theta^{\circ}$} can be excluded by
adding $s\det(I-G( {\theta^{\circ},\theta^{\bullet\star}}))-1=0$ with an auxiliary variable $s$.
The lifted form avoids matrix inversion, preserves the sparsity
of the network equations, and provides a known solution
$(\theta {^{\circ\star}},X^\star)$ for initializing monodromy methods  {of Section~\ref{subsec:computation}.}
However, it introduces
$(n-n_{\mathcal C})n_{\mathcal B}$ additional variables,
corresponding to the unmeasured entries of $X$.
Thus, the lifted system has
$m^{\circ}+(n-n_{\mathcal C})n_{\mathcal B}$ variables, compared with
 {$m^{\circ}$} in the eliminated form \eqref{eq:fibsysA}.

We next exploit the sparsity of the lifted system
to bound the generic identifiability degree.

\subsection{Upper bounds on $d$}
\label{sec:bounds}
 {We now provide an a priori bound on $d$ from the network
structure alone, without solving the fiber system.}

A bound on $d$ follows from \eqref{eq:bilinear}. We recall the
needed notions. The rows of $X$ indexed by measured nodes are
substituted from $CX=Y^{\star}$, so the variables of
\eqref{eq:bilinear} are  {$\theta^{\circ}=(\theta_1,\dots,\theta_{m^{\circ}})$}
and the entries $X_{jr}$ with $j\notin\mathcal C$. Write them as a
single list $v=(v_1,\dots,v_{N_v})$, with
 {$N_v=m^{\circ}+n_X$}. A monomial is a product
$v^{\alpha}=\prod_{\ell}v_{\ell}^{\alpha_{\ell}}$, encoded by its
exponent vector $\alpha\in\mathbb Z_{\ge0}^{N_v}$, whose
$\ell$-th entry is the power of $v_{\ell}$. For a variable
$v_{\ell}$ we write $\mathbf e_{v_{\ell}}$ for its unit exponent
vector, with a $1$ in position $\ell$ and $0$ elsewhere. Thus
$\mathbf e_{\theta_e}$ encodes the monomial $\theta_e$,
$\mathbf e_{X_{jr}}$ encodes $X_{jr}$,
$\mathbf e_{\theta_e}+\mathbf e_{X_{jr}}$ encodes the product
$\theta_eX_{jr}$, since exponents add under multiplication, and
the zero vector encodes the constant monomial. The \emph{support}
of a polynomial is the set of exponent vectors of the monomials
occurring in it, and its \emph{Newton polytope} is the convex
hull of the support \cite[Ch.~7, \S1]{CLOUAG}.

We use the eliminated form \eqref{eq:fibsysA} in the second
example of Section~\ref{sec:example} {, with the known
gains fixed at $g=(1,\dots,1,2)$,} to explain these concepts. Its
first entry is $h_{1}(\theta^{\circ})-A=x+y+xy-A$, with
 {$\theta^{\circ}=(x,y,w,z)$}. Its monomials are $x$,
$y$, $xy$ and the constant, encoded by the exponent vectors
$(1,0,0,0)$, $(0,1,0,0)$, $(1,1,0,0)$ and $(0,0,0,0)$, so the
support is these four vectors and the Newton polytope is their
convex hull, the unit square in the $(x,y)$ coordinate plane.

  Equation $(i,r)$ of \eqref{eq:rowform} contains the constant
$B_{ir}$, the variable $X_{ir}$, one variable $X_{jr}$ for each
known in-edge $(i,j) $, and one product $\theta_{e}X_{jr}$ for each
unknown in-edge  {$e=(i,j)\in E^{\circ}$}. After the substitution, a term
$X_{jr}$ with $j\in\mathcal C$ becomes a constant, and a term
$\theta_eX_{jr}$ with $j\in\mathcal C$ becomes a multiple of
$\theta_e$. 
Let $\mathcal A_i^\circ=\mathcal A_i^1\cup\mathcal A_i^2$,
where
\begin{align*}
\mathcal A_i^1
&=\{\mathbf e_{\theta_e}+\mathbf e_{X_{jr}}:
 {e=(i,j)\in E^{\circ}},\ j\notin\mathcal C\},\\
\mathcal A_i^2
&=\{\mathbf e_{\theta_e}:
{e=(i,j)\in E^{\circ}},\ j\in\mathcal C\}.
\end{align*}
The support
of equation $(i,r)$ is therefore
\[
 \mathcal A_{(i,r)}=\{0\}\cup\{\mathbf e_{X_{ir}}\}
 \cup\{\mathbf e_{X_{jr}}: j\in N_i^{\bullet}\setminus\mathcal C\}
 \cup \mathcal A_i^\circ,
\]
with $\mathbf e_{X_{ir}}$ omitted when $i\in\mathcal C$, and its
Newton polytope is
$P_{(i,r)}=\operatorname{conv}\mathcal A_{(i,r)}$. For $N_v$
polynomials in $N_v$ variables with Newton polytopes
$P_1,\dots,P_{N_v}$, the \emph{mixed volume}
$\mathrm{MV}(P_1,\dots,P_{N_v})$ is the coefficient of
$\lambda_1\cdots\lambda_{N_v}$ in
$\operatorname{vol}(\lambda_1P_1+\cdots+\lambda_{N_v}P_{N_v})$,
with $+$ the Minkowski sum \cite[Ch.~7, \S4]{CLOUAG}. It is
normalized so that $N_v$ generic affine equations have mixed volume
one. We write
$N_P=\mathrm{MV}\big(P_{(i,r)}:\,i=1,\dots,n,\
r=1,\dots,n_{\mathcal B}\big)$.

\begin{theorem}[BKK bound]\label{thm:bkk}
Under \eqref{eq:ranktest} and $m^{\circ}=p$,
\begin{equation}\label{eq:bkk}
 d\le N_P
 \le \prod_{i:\,m_i\ge1}\binom{n_{\mathcal B}}{m_i},
\end{equation}
where $m_i$ is the number of unknown in-edges of node
$i$.
\end{theorem}

\begin{proof} 
First, Proposition~\ref{prop:degree} shows that $d$ is finite. By
Lemma~\ref{lem:lift}, $d$ is the number of solutions of
\eqref{eq:bilinear} with $\theta^{\circ}\in\Theta^{\circ}$.
By Bernstein's theorem, the number of isolated solutions with all
coordinates nonzero is at most the mixed volume of the Newton
polytopes, with equality for generic coefficients
\cite{Bernstein1975}, \cite[Ch.~7, Thm.~5.4]{CLOUAG}, and the
fiber lies in this set since $\theta_e\neq0$ for every unknown
edge and the latent responses are generically nonzero. This gives
$d\le N_P$. For the second inequality, each $P_{(i,r)}$ is
contained in the Minkowski sum of the simplices spanned by
$\{0\}\cup\{\mathbf e_{\theta_e}:e=(i,j)\in E^{\circ}\}$
and $\{0\}\cup\{\mathbf e_{X_{jr}}:j\notin\mathcal C\}$. By the
monotonicity of mixed volume under polytope inclusion
\cite[Prop.~2.1(7)]{AverkovBorgerSoprunov2021}, the mixed volume
is bounded above by that of the enlarged polytopes, which equals
the multihomogeneous B\'ezout bound
$\prod_{i:\,m_i\ge1}\binom{n_{\mathcal B}}{m_i}$
\cite{MorganSommese1987}.
\end{proof}

The conservativeness of these bounds is discussed on the example
in Section~\ref{sub:example:degree}.

Bernstein's theorem applies equally to the eliminated form
\eqref{eq:fibsysA}, with the Newton polytopes of the entries of
$h(\theta^{\circ},\theta^{\bullet\star})-h(\theta^{\star})$
in the $m^{\circ}$ unknowns, and the two bounds differ in
general.

Beyond measuring the ambiguity, these upper bounds affect the
cost of computing the exact degree $d$, as discussed next.  


\subsection{Numerical computation of $d$}
\label{subsec:computation}
Deciding whether a polynomial system has a solution is NP-hard \cite{blum1998complexity},
and the number of isolated solutions can grow exponentially with
the number of variables, so every method that computes all of
them has exponential worst-case cost. The methods differ in the
quantity that governs this cost, and we describe representative
ones.

\emph{Multistart Newton} solves the fiber system from many random
complex starting points and counts the distinct solutions. It is
fast and simple but carries no completeness guarantee, so it
yields only a lower bound on $d$, suitable for a first
exploration. 
\emph{Gr\"obner elimination} reduces the fiber system to a
univariate polynomial whose degree equals $d$, exactly over the
rationals, and recovers the fiber in closed form. It finds all
solutions by construction. Its cost grows exponentially with the
number $m^\circ$ of parameters, so it suits small networks.
\emph{Homotopy continuation} tracks solution paths from a start
system with known solutions to the target system. For a generic
choice of the start system, the endpoints of these paths include all
isolated solutions of the target system \cite[Thm.~1]{morgan1989coefficient}.
Variants differ in the
start system, and the cost is one tracked path per unit of the
corresponding bound in \eqref{eq:bkk}, the multihomogeneous
B\'ezout bound \cite{MorganSommese1987} or, for the polyhedral
homotopy, the mixed volume $N_P$ \cite{HuberSturmfels1995}, both
exponential in $m^\circ$ in general. 
It
suits sparse networks with moderate bounds.
\emph{Monodromy} generates fiber points by tracking solutions
along loops in the observation space and certifies completeness by
the trace test \cite{DuffHillJensenLeeLeykinSommars2019}. Its cost is output-sensitive. It
tracks the solutions themselves, so its cost is governed by $d$. It is
therefore preferred when $d \ll N_P$. The homotopy and monodromy methods are implemented
in standard software \cite{BreidingTimme2018}.

The choice of computational method depends on the size and structure of the network. Gr\"obner basis methods enable exact computation for small polynomial systems, while homotopy continuation exploits polynomial structure to recover isolated solutions. Monodromy methods offer an alternative when the generic fiber is relatively small, provided that completeness can be established. Together, these methods provide complementary approaches to determining the generic identifiability degree.

\begin{remark}
For the question of generic global identifiability, the degree
need not be computed in full, since only the cases $d=1$ and
$d\ge2$ must be distinguished. Any computed fiber point distinct
from $\theta^{\star}$ is verified by substitution into
\eqref{eq:fibsysA} and refutes $d=1$. Multistart Newton therefore
yields a rigorous negative answer as soon as it finds a second
point, although it carries no completeness guarantee, and the
same holds for monodromy. The confirmation of $d=1$ requires a
completeness argument, provided by the trace test or by the
methods with a priori guarantees, and its cost by monodromy is
governed by $d$, so the confirmation is cheap precisely when the
fiber is small.
\end{remark}

 \subsection{Illustration on the Example}
 \label{sub:example:degree}
We illustrate the degree computation and the preceding bounds
using the $8$-node network of Section~\ref{sec:example} with the
known gains $g=(1,\dots,1,2)$. Since the network is
small, the eliminated form \eqref{eq:fibsysA} allows exact
computation by Gr\"obner elimination.

Consider the rational point
$\theta^{\circ\star}=
\Big(\tfrac37,-\tfrac53,\tfrac29,\tfrac{11}{4}\Big)$, with
observation
$h(\theta^\star)=
\Big(-\tfrac{41}{21},\tfrac17,-\tfrac4{63},\tfrac{103}{84}\Big)$.
The lexicographic Gr\"obner basis of
$\langle {h(\theta^{\circ},\theta^{\bullet\star})}-h(\theta^\star)\rangle$,
with variable order $w\succ z\succ y\succ x$, is
\begin{equation}\label{eq:gb}
 \Big\{\,w-x+\tfrac{13}{63},\ z+x-\tfrac{89}{28},\
 y-x+\tfrac{44}{21},\ x^{2}-\tfrac{2}{21}x-\tfrac17\,\Big\}.
\end{equation}
The univariate polynomial factors as
\[
x^2-\tfrac{2}{21}x-\tfrac17=\tfrac1{21}(3x+1)(7x-3).
\]
Hence the fiber has the two points
$\Big(\tfrac37,-\tfrac53,\tfrac29,\tfrac{11}{4}\Big)$ and
$\Big(-\tfrac13,-\tfrac{17}{7},-\tfrac{34}{63},\tfrac{295}{84}\Big)$.
The probe was drawn at random, and
$g_5g_7-g_6g_8=-1$ together with
$L(\theta^{\star})=-(x^{\star}+y^{\star}+2)=-\tfrac{16}{21}$
places $\theta^{\star}$ outside the exceptional set, so the count
is the generic degree, $d=2$.

The bounds are attained for generic coefficients but the
coefficients of \eqref{eq:bilinear} are structured, so they can be
conservative. For the multihomogeneous B\'ezout bound,
the nodes $c,d,m_1,m_2$ each have one unknown
in-edge, yielding
\[
\prod_{i:m_i\ge1}\binom{n_{\mathcal B}}{m_i}
=\binom21^4=16.
\]
In contrast, the Newton polytopes of the eliminated
system \eqref{eq:fibsysA} have mixed volume two,
which equals the generic identifiability degree. 

\section{Achieving generic global identifiability}
\label{sec:reduction}

Suppose the computation of $d$ returns $d\ge2$,
together with the fiber
$\mathcal{X}_{\theta^{\star}}=\{\theta^{\circ(1)},\dots,\theta^{\circ(d)}\}$
with $\theta^{\circ(1)}=\theta^{\circ\star}$.
Under full measurement or full excitation, if the local identifiability condition holds, then the generic identifiability degree $d=1$ \cite[Proposition 5.13]{LegatThesis2025}. 
Since \eqref{eq:ranktest} is
preserved under added signals, adding measurements or excitations
to a generically locally identifiable network therefore reaches
$d=1$ at the latest when all nodes are measured or all are
excited, and the theorems below identify which additions reduce
the degree.
Another way is to add a prior that selects the
true solution.  

\subsection{Separating signals}

For $j=1,\dots,d$, let
$X^{(j)}=(I-G(\theta^{\circ(j)},\theta^{\bullet\star}))^{-1}B\in
\mathbb{C}^{n\times n_{\mathcal B}}$ be the response matrix of the $j$-th
fiber point, let $X^{(j)}_{v\cdot}\in \mathbb{C}^{1\times n_{\mathcal B}}$
denote its row indexed by node $v$, and let
$c_{v}(j)=C(I-G(\theta^{\circ(j),\theta^{\bullet\star}}))^{-1}e_{v}$
denote the transfers from an excitation at $v$ to the measured
nodes.

\begin{definition}
\label{def:separating}
A node $v$ is \emph{measurement-separating} if the rows
$X^{(1)}_{v\cdot},\dots,X^{(d)}_{v\cdot}$ are not all equal, and
\emph{excitation-separating} if the transfers $c_{v}(1),\dots,c_{v}(d)$ 
 are not all equal.
\end{definition}

 Then we obtain degree reduction by adding separating measurement nodes.

\begin{thm}
\label{prop:sepmeas}
Let $v$ be measurement-separating, and let $d_{v}$ be the number of
fiber points $\theta^{\circ(j)}$ with
$X^{(j)}_{v\cdot}=X_{v\cdot}^{(1)}$. Then $d_{v}<d$, and the generic identifiability degree of the
network with $v$ added to the measured nodes is $d_{v}$. In particular, if the rows $X^{(j)}_{v\cdot}$ are pairwise
distinct, the degree becomes one.
\end{thm}

\begin{proof}
Measuring $v$ appends the entries of
$X_{v\cdot}(\theta^{\circ},\theta^{\bullet\star})$ to the
identification map, giving the augmented map
$\tilde h=(h,\,X_{v\cdot})$. Since $\tilde h$ contains $h$, its
Jacobian matrix $D_{\theta^{\circ}}\tilde h$ retains
full generic column rank, and Proposition~\ref{prop:degree}
applied to $\tilde h$ gives a generic degree $\tilde d$. The
fiber of $\tilde h$ through $\theta^{\star}$ consists of the
points of $\mathcal{X}_{\theta^{\star}}$ at which $X_{v\cdot}$
takes its value $X^{(1)}_{v\cdot}$, which are
exactly $d_{v}$ points. Since the exceptional sets of $h$ and
$\tilde h$ are lower-dimensional, a random $\theta^{\star}$ is
generic for both with probability one. Hence $\tilde d=d_{v}<d$
when $v$ is measurement-separating, and $\tilde d=1$ when the
rows are pairwise distinct.

\end{proof}

The corresponding result for an excitation-separating node follows analogously by interchanging rows and columns and its proof is omitted.

\begin{thm}
\label{prop:sepexci}
Let $v$ be excitation-separating, and let $d_{v}$ be the number
of fiber points $\theta^{\circ(j)}$ with
$c_{v}(j)=c_{v}(1)$. Then $d_{v}<d$, and the generic
identifiability degree of the network with an excitation added at
$v$ is $d_{v}$. In particular, if the transfers $c_{v}(j)$ are
pairwise distinct, the degree becomes one.
\end{thm}

\subsection{Prior Information}
Prior information can also resolve global ambiguity by
restricting the admissible parameter set to
$\Theta^{\circ}_{\mathrm p}\subseteq\Theta^{\circ}$, thereby excluding
fiber points inconsistent with the prior. 

The fiber is computed over $\mathbb{C}$, while the parameters of
a physical network are real, so realness itself is a prior that
excludes the fiber points with nonreal coordinates. Among the
real candidates, further prior knowledge of a module selects the
true network when the candidates differ in that module. Examples
include parameter bounds, known signs and inequality constraints,
and for dynamical networks strict properness, stability and
known feedthrough or DC gains. A nominal estimate
$\hat\theta^{\circ}$ with
$\|\hat\theta^{\circ}-\theta^{\circ\star}\|<\Delta/2$, where
$\Delta=\min_{j\ne1}\|\theta^{\circ(j)}-\theta^{\circ\star}\|$,
also selects $\theta^{\circ\star}$ uniquely as the closest fiber
point. If exactly one fiber point satisfies the prior
constraints, the unknown modules are uniquely identifiable under
the prior, and the computed fiber shows which available
constraints eliminate the ambiguity.

\subsection{Illustration on the example}

For the network of Section~\ref{sec:example} with
$g=(1,\dots,1,2)$, the fiber at
$\theta^{\circ\star}=(\tfrac37,-\tfrac53,\tfrac29,\tfrac{11}{4})$ is
$\theta^{\circ(1)}=\theta^{\circ\star}$ and
$\theta^{\circ(2)} =\Big(-\tfrac13,-\tfrac{17}{7},-\tfrac{34}{63},\tfrac{295}{84}\Big)$,
with latent responses differing at nodes $c$ and $d$, namely
$X^{(1)}_{c,1}=\tfrac37$ and $X^{(2)}_{c,1}=-\tfrac13$,
$X^{(1)}_{d,1}=-\tfrac{50}{21}$ and $X^{(2)}_{d,1}=-\tfrac{34}{21}$.
Hence $c$ and $d$ are measurement-separating, and $b$ is
excitation-separating, since an excitation at $b$ exposes the
transfer $y$ to $m_{1}$. Each of the following modifications was
verified to reduce the degree to one: measuring node $c$,
exciting node $b$, or moving the module $w$ to the
known ones. Prior knowledge of the sign of $x+y+2$ also
eliminates the ambiguity, since the two fiber points give
$\tfrac{16}{21}$ and $-\tfrac{16}{21}$, and so does
the constraint $x>0$, since they give $x=\tfrac37$ and
$x=-\tfrac13$.

\subsection{Algorithm for generic global identifiability}
\label{sub:algo}
\begin{algorithm}[t]
\caption{Achieving generic global identifiability}
\label{alg:repair}
\begin{algorithmic}[1]
\Require Network \eqref{eq:network}, excited nodes $\mathcal B$,
measured nodes $\mathcal C$, prior information on $\theta^{\circ}$ and $\theta^{\bullet}$
\Ensure Network \eqref{eq:network} has $d=1$
\State Verify \eqref{eq:ranktest} at a random $\theta$; if it
fails, stop, the network is not generically locally identifiable
\State Draw a random $\theta^{\star}$ and compute $d$ and the
fiber $\mathcal X_{\theta^{\star}}$ by a method of
Section~\ref{subsec:computation}
\While{$d\ge2$}
  \State From $\mathcal X_{\theta^{\star}}$, determine the
  measurement-separating nodes, the excitation-separating nodes,
  and the priors that distinguish the fiber points
  \State Select one repair among them by its degree $d_{v}$ after
  the repair and its implementation cost
  \State Apply the repair, update $h$, and recompute $d$ and
  $\mathcal X_{\theta^{\star}}$
\EndWhile
\State \Return the final pattern, the priors used, and the fiber
$\{\theta^{\circ\star}\}$
\end{algorithmic}
\end{algorithm}

The preceding results combine into Algorithm~\ref{alg:repair},
which verifies generic local and generic global identifiability of
a given network and, when the network is only generically locally
identifiable, adds excitations, measurements, or priors until
generic global identifiability is achieved.\footnote{An
interactive implementation, with the example of this paper
preloaded, is available at
\url{https://nana-w.github.io/Network-identifiability/}. It runs
the rank test, computes the degree by the methods of
Section~\ref{subsec:computation}, and performs the repair analysis
of this section. The repository also contains scripts reproducing
the computations of this paper.} Condition \eqref{eq:ranktest} is
verified with probability one by one rank evaluation at a random
point \cite{LegatHendrickxCDC,LegatThesis2025}, and under it the
degree $d$ is computed at a random $\theta^{\star}$, with $d=1$
equivalent to generic global identifiability by
Theorem~\ref{prop:trichotomy}. If $d\ge2$, the computed fiber
reveals the separating nodes and the distinguishing priors, and
Theorems~\ref{prop:sepmeas} and~\ref{prop:sepexci} give the degree
each repair leaves, so a repair can be chosen by its effect and
its cost. Each separating repair strictly reduces $d$, so the loop
terminates, either with $d=1$ or because no repair remains.

\section{Conclusion}
\label{sec:con}
In this paper, we introduced the generic identifiability degree \(d\) as a quantitative link between generic local and generic global identifiability of dynamic networks. We showed that the two notions coincide precisely when \(d=1\), whereas \(d>1\) implies that a generic observation is consistent with $(d-1)$ additional spurious candidate networks. 
We further developed computable bounds and numerical procedures for determining \(d\) using tools from computational algebraic geometry. Finally, when \(d>1\), we proposed strategies for resolving the remaining ambiguities and reducing the identifiability degree to one by incorporating additional measurements, excitations, or prior information. These results provide a systematic framework for moving from local to global identifiability in dynamic network identification.

\bibliographystyle{IEEEtran}
\bibliography{bib}

\end{document}